\documentclass[aps,prl,showpacs,amsmath,twocolumn,amssymb,superscriptaddress,letterpaper,floatfix]{revtex4}

\usepackage{graphicx,color}
\usepackage{amssymb}   
\usepackage{amsmath}
\usepackage{epstopdf}
\usepackage{natbib}
\usepackage[hidelinks]{hyperref}
\usepackage{bm}
\IfFileExists{microtype.sty}{\usepackage{microtype}}{}
\IfFileExists{soul.sty}{\usepackage{soul}}{}
\usepackage{cancel} 
\usepackage{chngcntr}
\ifdefined\DeclareUnicodeCharacter
  \DeclareUnicodeCharacter{2020}{\ensuremath{\dagger}}
\fi

\begin{document}
\lefthyphenmin=2\relax
\righthyphenmin=3\relax

\preprint{APS/123-QED}

\title{Deterministic Majorana braiding through quantum-dot-mediated fusion feedback}

\author{Yuanlong Sun}
\affiliation{School of Physics, MOE Key Laboratory for Non-equilibrium Synthesis and Modulation of Condensed Matter, Xi’an Jiaotong University, Xi’an 710049, China}

\author{Yijia Wu}
\affiliation{Interdisciplinary Center for Theoretical Physics and Information Sciences, Fudan University, Shanghai 200433, China}
\affiliation{Hefei National Laboratory, Hefei 230088, China}

\author{Jie Liu}
\thanks{Corresponding author: jieliuphy@xjtu.edu.cn}
\affiliation{School of Physics, MOE Key Laboratory for Non-equilibrium Synthesis and Modulation of Condensed Matter, Xi’an Jiaotong University, Xi’an 710049, China}
\affiliation{Hefei National Laboratory, Hefei 230088, China}

\author{X. C. Xie}
\affiliation{International Center for Quantum Materials, School of Physics, Peking University, Beijing 100871, China}
\affiliation{Interdisciplinary Center for Theoretical Physics and Information Sciences, Fudan University, Shanghai 200433, China}
\affiliation{Hefei National Laboratory, Hefei 230088, China}

\begin{abstract}
Braiding Majorana zero modes (MZMs) is a fundamental operation in topological quantum computation. Measurement-based braiding enables non-Abelian operations through fermion-parity measurements without physically moving MZMs; 
however, its stochastic outcomes introduce byproduct operations that must be tracked or corrected. To overcome this limitation, we propose a scheme for deterministic Majorana braiding through quantum-dot-mediated fusion feedback. 
The key observation underlying our scheme is that a quantum dot (QD) can both resolve and coherently manipulate Majorana fusion channels. 
In particular, sequential coupling to the two MZMs drives a nontrivial fusion loop that imparts a relative phase of $\pi$ between their fusion channels. 
The resulting operation, known as a full braid, is equivalent to exchanging the two MZMs twice in the same direction. 
We show that a single full braid applied to the MZM pair identified by the measurement record suffices to remove the byproduct operation and recover the desired braiding operation. 
Importantly, both parity readout and fusion feedback can be implemented within the same QD--MZM architecture through purely electrical control. Our scheme thus offers a promising route toward more reliable topological quantum computation.

\end{abstract}


\maketitle
\frenchspacing
\setlength{\textfloatsep}{12pt plus 2pt minus 2pt}



\textit{Introduction.}
The non-Abelian statistics of Majorana zero modes (MZMs)
offer a promising route to topological quantum
computation~\cite{kitaev,nayak}.
When well-separated MZMs are exchanged adiabatically,
the resulting unitary transformation depends, up to an
overall phase, only on the topology of their
trajectories~\cite{Ivanov}.
Majorana braiding thus enables the realization of
topologically protected Clifford gates, a key ingredient
of fault-tolerant quantum computation.
Despite substantial experimental progress~\cite{kou,Marcus,deng2,perge,PJJ1,PJJ2,QZB2,Mk1,Mk2,Mk3,Mk4}, the unambiguous identification of MZMs in solid-state systems remains an outstanding challenge~\cite{Jie1,brouwer,Aguado,AguadoN,ABSM,Moore,ChunXiao1,Aguado2,Wimmer,Tewari,075161,013377}.
Demonstrating their non-Abelian braiding statistics would provide compelling evidence for their presence and, at the same time, establish their potential for quantum information processing. 
Recent advances in single-shot fermion-parity readout now open up the prospect of moving beyond static signatures of MZMs towards the direct exploration of their non-Abelian dynamics~\cite{Mq4,KC}.

The most direct approach to braiding, proposed by Alicea and co-workers, involves physically exchanging MZMs along a network of topological wires by tuning local gate voltages~\cite{alicea3}. 
Despite its conceptual simplicity, the precise control of MZM motion remains experimentally challenging.
An alternative is measurement-based braiding, pioneered by Bonderson et al.~\cite{Bonderson08} and subsequently developed for Majorana systems~\cite{Karzig17,VijayFu16}. 
This approach has become a central element of Microsoft Quantum’s roadmap towards fault-tolerant quantum computation~\cite{Roadmap25}. Through anyonic teleportation, a sequence of projective parity measurements generates the desired braiding transformation without physically moving MZMs. 
Recent demonstrations of single-shot parity readout
by Microsoft Azure Quantum~\cite{Mq4} and
van Loo et al.~\cite{KC} have brought this approach
closer to experimental realization. However, random measurement outcomes can introduce
byproduct operations that are typically addressed through
forced measurements or Pauli-frame tracking~\cite{Bonderson08,Zheng16,Tran20}.
Zhang et al.~\cite{Zhang24} proposed correcting these
byproducts through outcome-dependent full braids.
Their magnetic implementation relies on rotating the
magnetization of a ferromagnetic insulator coupled to
the helical edge of a two-dimensional topological insulator.
Extending such physical corrections to a broader class
of Majorana junctions remains challenging.

The quantum dots (QDs) widely employed for parity readout
in measurement-based architectures~\cite{Karzig17,Roadmap25}
offer a natural route to more general electrical feedback.
Flensberg proposed realizing non-Abelian operations
through single-electron transfer~\cite{Flensberg11}.
In our previous work, we developed a QD-assisted
geometric braiding scheme based on closed paths in
parameter space~\cite{Liu21} and subsequently revealed
the connection between charge transfer and Majorana
fusion through distinct fusion loops~\cite{Zhang26}.
These advances suggest that, with independently tunable
QD--MZM tunnel couplings, the same QD could coherently
manipulate the very fusion channels it resolves during
parity readout.
The experimental feasibility of such electrical control
is further supported by recent observations of Rabi
oscillations in coupled minimal Kitaev chains, where
Zatelli et al.~\cite{Zatelli26} demonstrated that the
fermion parity of an individual chain can be switched
by simply pulsing an auxiliary QD through resonance.

Here, we propose a deterministic Majorana braiding scheme
that combines projective parity measurements with
QD-mediated fusion feedback.
Each measurement branch preserves the encoded quantum
information, and the measurement record identifies a
byproduct that can be removed by at most one full braid.
The same QD used for parity readout implements the
correction through a nontrivial fusion loop that imparts
a relative phase of $\pi$ between the two fusion channels
of the MZM pair.
Under appropriate operating conditions, the resulting
full braid is insensitive to the precise trajectory
of the fusion loop.
We further show that selecting complementary fusion
channels in successive charge transfers suppresses the
unwanted relative dynamical phase induced by residual
tunneling, while preserving the intrinsic $\pi$ phase
difference of the full braid.

\begin{figure}
\centering
\includegraphics[width=3.25in]{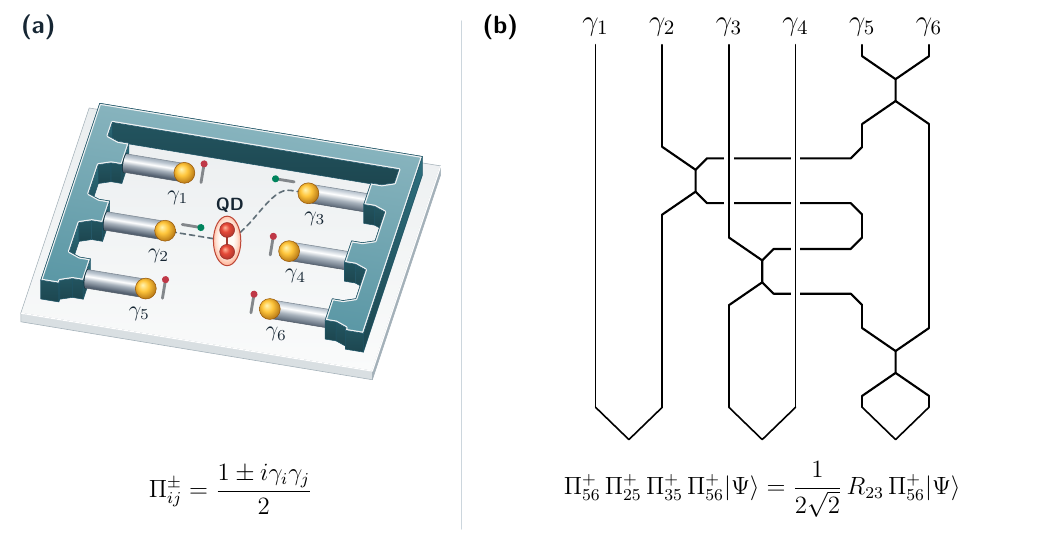}
\caption{
(a) Schematic of the six-MZM setup. The QD is coupled to
$\gamma_i$ and $\gamma_j$ to measure their joint parity.
(b) Measurement-based exchange of $\gamma_2$ and $\gamma_3$
using $\gamma_5$ and $\gamma_6$ as the ancillary pair.
After preparing $P_{56}=+1$, we measure $P_{35}$, $P_{25}$
and $P_{56}$ in this order. The diagram shows the branch
with all three outcomes equal to $+1$.
}
\label{fig:setup}
\end{figure}

\textit{Non-Abelian braiding through projective measurements.}---
Within the measurement-only framework, non-Abelian braiding
can be realized through a sequence of projective fermion-parity
measurements~\cite{Bonderson08,Zheng16,Zheng15}.
Two spatially separated MZMs, $\gamma_i$ and $\gamma_j$, form
a nonlocal fermionic mode $f_{ij}=(\gamma_i+i\gamma_j)/2$
with parity $P_{ij}=i\gamma_i\gamma_j$.
The two fusion channels, corresponding to even ($p_{ij}=-1$)
and odd ($p_{ij}=+1$) parity, can be resolved through the
charge response of a QD coupled to both MZMs
[Fig.~\ref{fig:setup}(a)].
The corresponding projection operators are
\begin{equation}
\Pi_{ij}^{\pm}=\frac{1\pm P_{ij}}{2}.
\label{eq:pair}
\end{equation}

The four data MZMs $\gamma_1,\ldots,\gamma_4$ encode a
qubit with $Z_L=-P_{12}$ and $X_L=-P_{23}$. We fix
$i\gamma_1\gamma_2\gamma_3\gamma_4\gamma_5\gamma_6=+1$
and use $\gamma_5$ and $\gamma_6$ as the ancillary pair.
To illustrate the exchange of $\gamma_2$ and $\gamma_3$,
we prepare $P_{56}=+1$ and successively measure $P_{35}$,
$P_{25}$ and $P_{56}$ [Fig.~\ref{fig:setup}(b)].
For all positive outcomes, we obtain
\begin{equation}
\Pi_{56}^{+}\Pi_{25}^{+}\Pi_{35}^{+}\Pi_{56}^{+}
=\frac{1}{2\sqrt{2}}R_{23}\Pi_{56}^{+},
\label{eq:positive}
\end{equation}
where $R_{ij}=(1+\gamma_i\gamma_j)/\sqrt{2}$ is the
elementary braiding operator satisfying
$R_{ij}^{\dagger}\gamma_iR_{ij}=\gamma_j$ and
$R_{ij}^{\dagger}\gamma_jR_{ij}=-\gamma_i$.

However, the measurement outcomes are intrinsically stochastic,
which may lead to a reversal of the braiding direction, a change
in the ancillary fusion channel, or both. To account for arbitrary
measurement outcomes, we denote the initial ancillary parity by
$a$ and the outcomes of $P_{35}$, $P_{25}$ and $P_{56}$
by $c$, $b$ and $a_f$, respectively. The resulting transformation can then be expressed as
\begin{equation}
\begin{aligned}
K_R
&=\Pi_{56}^{a_f}\Pi_{25}^{b}\Pi_{35}^{c}\Pi_{56}^{a}\\
&=\frac{(bP_{25})^h}{2\sqrt{2}}R_{23}^{bc}\Pi_{56}^{a},
\end{aligned}
\label{eq:branch}
\end{equation}
where $h=(1-aa_f)/2$. The product $bc$ determines the braiding
direction, whereas $h$ characterizes the change in the ancillary
fusion channel. Since $K_R^\dagger K_R=\Pi_{56}^{a}/8$, all eight
measurement records are equally probable, irrespective of the
encoded quantum state.

Remarkably, all these measurement-induced byproducts can be
eliminated by at most one full braid. The underlying principle
follows directly from the action of a full braid
$M_{ij}=R_{ij}^{2}=\gamma_i\gamma_j$, which reverses the signs
of both participating MZMs while leaving the others unchanged,
\begin{equation}
M_{ij}\gamma_k M_{ij}^{\dagger}
=(-1)^{\delta_{ik}+\delta_{jk}}\gamma_k.
\label{eq:full_braid}
\end{equation}
Consequently, for an arbitrary set $\mathcal{S}$ containing
an even number of MZMs, the corresponding parity projector
$\Pi_{\mathcal{S}}^{s}=(1+sP_{\mathcal{S}})/2$ obeys the
general relation
\begin{equation}
M_{ij}\Pi_{\mathcal{S}}^{s}M_{ij}^{\dagger}
=\Pi_{\mathcal{S}}^{(-1)^Ns},
\label{eq:parity_flip}
\end{equation}
where $N=|\{i,j\}\cap\mathcal{S}|$ denotes the number of shared
MZMs. A full braid therefore interchanges the two fusion channels
when $N$ is odd and preserves them when $N$ is even.

\begin{table}[t]
\centering
\caption{Outcome-dependent full-braid corrections for
the exchange of $\gamma_2$ and $\gamma_3$.}
\label{tab:correction_table}
\renewcommand{\arraystretch}{1.4}
\setlength{\tabcolsep}{5pt}
\begin{tabular*}{\columnwidth}
{@{\extracolsep{\fill}}cccc@{}}
\hline\hline
$a_f$ & $bc$ & Resulting operation & Correction $C_R$ \\
\hline
$a$  & $+1$ & $R_{23}$            & $I$      \\
$a$  & $-1$ & $R_{23}^{-1}$       & $M_{23}$ \\
\hline
$-a$ & $+1$ & $P_{25}R_{23}$      & $M_{52}$ \\
$-a$ & $-1$ & $P_{25}R_{23}^{-1}$ & $M_{35}$ \\
\hline\hline
\end{tabular*}
\end{table}

Following this principle, when $a_f=-a$, the full braid
$M_{52}=iP_{25}$ restores the initial ancillary fusion channel
through $M_{52}\Pi_{56}^{-a}M_{52}^{\dagger}=\Pi_{56}^{a}$
and simultaneously removes the factor $P_{25}$ in
Eq.~(\ref{eq:branch}) up to a global phase.
Similarly, an inverse exchange arising from $bc=-1$ can be
corrected through $M_{23}R_{23}^{-1}=R_{23}$.
When both corrections are required, their product reduces
to a single full braid,
\begin{equation}
M_{23}M_{52}
=\gamma_2\gamma_3\gamma_5\gamma_2
=M_{35}.
\label{eq:combine}
\end{equation}
Thus, applying the outcome-dependent correction $C_R$
summarized in Table~\ref{tab:correction_table} yields
\begin{equation}
C_R K_R=\frac{(ib)^h}{2\sqrt{2}}
R_{23}\Pi_{56}^{a}.
\label{eq:correctR}
\end{equation}
The desired braiding transformation is therefore recovered
independently of the measurement outcomes, up to a global
phase, while the initial ancillary fusion channel is restored.
The remaining challenge is to implement these full-braid
corrections within the same physical architecture used for
parity measurements.

\textit{Full braiding through coherent control of fusion channels.}---
Although the measurement-induced byproducts can be tracked
in a classical Pauli frame, their physical correction
requires the implementation of full braids.
Here, we show that the QD used for parity readout can
itself mediate robust full braiding through Majorana fusion.

The QD--MZM hybrid system is described by the Hamiltonian
\begin{equation}
H_M=E_d d^\dagger d
+i\sum_i(t_i d^\dagger+t_i^*d)\gamma_i,
\label{eq2}
\end{equation}
where $E_d$ is the QD energy level and $t_i$ is the
tunnelling amplitude between the QD and $\gamma_i$.
For parity readout, the QD is simultaneously coupled
to two MZMs in the cotunnelling regime, where interference
between the two tunnelling paths enables their fusion
channels to be distinguished~\cite{Mq4,Karzig17,Mq2}.

Remarkably, even a conventional QD can participate in
nontrivial Majorana fusion processes~\cite{Zhang26}.
To illustrate this, we consider a QD coupled to a single
MZM $\gamma_i$ and decompose its fermionic mode as
$d=e^{i\theta_i}(\gamma_A+i\gamma_B)/2$,
where $\theta_i=\arg(t_i)$.
Up to an additive constant, Eq.~(\ref{eq2}) reduces to
\begin{equation}
H_M=\frac{iE_d}{2}\gamma_A\gamma_B
+i|t_i|\gamma_A\gamma_i.
\label{eq:fusion_H}
\end{equation}
The two terms describe competing fusion processes.
While $E_d$ controls the fusion between the two Majorana
components of the QD, $|t_i|$ controls the fusion between
$\gamma_A$ and $\gamma_i$.
Their independent tunability allows distinct fusion paths
to be engineered entirely through local gate voltages.

\begin{figure}[t]
\centering
\includegraphics[width=3.25in]{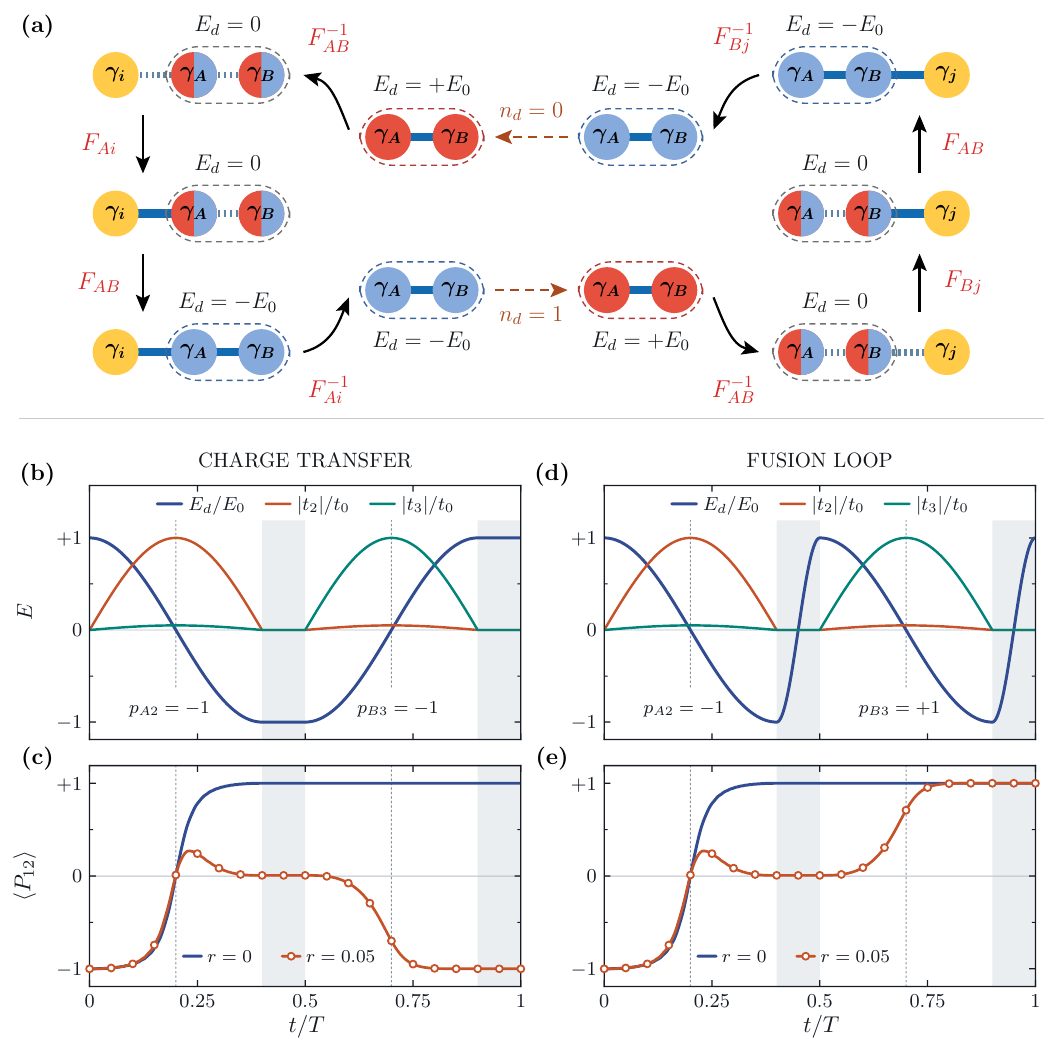}
\caption{Full braiding through complementary fusion channels.
(a) Successive sweeps of $E_d$ from $E_0$ to $-E_0$
load the QD through $\gamma_i$ (left) and empty it through
$\gamma_j$ (right).
$F_{\mu\nu}$ and $F_{\mu\nu}^{-1}$ denote fusion and splitting
of the indicated pair. Dashed arrows mark the restoration
of $E_d$ to $E_0$ at fixed occupation $n_d$.
(b), (d) Gate pulses for conventional charge transfer and
the fusion loop, respectively, at $r=0.05$.
The QD is isolated during the shaded intervals.
Resetting $E_d$ between sweeps changes the fusion channel
at the second resonance from $p_{B3}=-1$ in (b) to $+1$ in (d).
(c), (e) Corresponding evolution of $\langle P_{12}\rangle$
for $r=0$ (blue lines) and $r=0.05$ (red circles), where $r$
is the ratio of residual to active tunnel amplitudes.
In (b)--(e), $(i,j)=(2,3)$, with $\arg(t_3/t_2)=\pi/2$
when both couplings are finite.
The QD is initially empty, with $p_{12}=-1$ and $p_{56}=+1$.
Each sweep lasts $T_s=0.4T$, with $E_0=6t_0$ and
$T=116.25\,\hbar/t_0$.}
\label{fig:charge_transfer}
\end{figure}

Figure~\ref{fig:charge_transfer}(a) illustrates a fusion
loop in which $\gamma_i$ and $\gamma_j$ couple successively
to $\gamma_A$ and $\gamma_B$, respectively.
Initially, the QD is isolated and $E_d=E_0>0$, so that
$\gamma_A$ and $\gamma_B$ fuse in the vacuum channel
and the QD is empty.
As we adiabatically lower $E_d$ to zero and increase
$|t_i|$, $\gamma_A$ fuses with $\gamma_i$ in the vacuum
channel, leaving $\gamma_B$ unpaired.
Lowering $E_d$ further to $-E_0$ while switching off $|t_i|$
recombines $\gamma_A$ and $\gamma_B$ in the fermionic
channel, transferring one electron from the topological
superconductor to the QD.
This transfer acts on the Majorana system as $\gamma_i$,
up to an overall phase~\cite{Flensberg11}.

Returning the electron through the same MZM would yield
the identity, $\gamma_i^2=1$.
Instead, we isolate the occupied QD and restore $E_d$ to
$E_0$ without changing its occupation.
During the second sweep from $E_0$ to $-E_0$, $\gamma_B$
fuses with $\gamma_j$ in the fermionic channel at resonance.
Once the QD has emptied, we isolate it and restore $E_d$
to $E_0$ to close the loop. The two transfers together give
\begin{equation}
\begin{aligned}
U_{\mathrm{eff}}
&={}_d\langle 0|U_{\mathrm{loop}}|0\rangle_d\\
&=e^{i\chi}\gamma_j\gamma_i
\propto M_{ij},
\end{aligned}
\label{eq:fusion_loop}
\end{equation}
where $\chi$ denotes an overall phase.
The resulting operation is equivalent to a full braid
between $\gamma_i$ and $\gamma_j$, introducing a relative
phase of $\pi$ between their two fusion channels,
\begin{equation}
M_{ij}=-i\left(\Pi_{ij}^{+}-\Pi_{ij}^{-}\right).
\label{eq:fusion_braid}
\end{equation}

An important advantage of this fusion-based approach
is that the QD couples to only one MZM at a time.
Consequently, the tunnelling phases contribute only
to the overall phase $\chi$, even when the two MZMs
couple to different Majorana components of the QD.
Provided that coherent charge transfer is complete
and residual Majorana hybridization is negligible,
the resulting full braid is insensitive to the details
of the control trajectory and requires no precise
adjustment of the superconducting phase difference,
while earlier QD-based braiding protocols require a
specific superconducting phase bias to preserve the
degeneracy of the two fusion channels~\cite{Flensberg11,Liu21}.

\textit{Dynamical phase suppression in a fusion loop.}
In realistic devices, residual tunneling between the QD and
the nominally inactive MZM is difficult to eliminate.
Such residual coupling lifts the degeneracy between the two
Majorana fusion channels, introducing an additional relative
dynamical phase that can compromise the fidelity of full
braiding~\cite{Krojer22}.
The fusion loop suppresses this phase by selecting
complementary fusion channels in the two transfers.

To elucidate the role of the fusion loop, we first consider
the case in which the intermediate restoration of the QD
energy level is omitted. The protocol then reduces to the
conventional charge-transfer scheme~\cite{Flensberg11},
as illustrated in Fig.~\ref{fig:charge_transfer}(b).
An electron is transferred to the QD through $\gamma_2$
by lowering $E_d$ from $E_0$ to $-E_0$ and subsequently
transferred back through $\gamma_3$ by reversing the sweep.
In the absence of residual tunneling, this process realizes
the full braid $M_{23}$, which reverses the fermion parity
$P_{12}$.
However, since both transfers proceed along the lower-energy
branch, the relative dynamical phases induced by residual
tunneling accumulate during the two transfers.
For the sweep duration used here, a residual coupling
of just $r=0.05$ induces an additional relative dynamical
phase of nearly $\pi$, effectively canceling the intrinsic
$\pi$ phase difference of the full braid.
Thus, the full-braid operation fails almost completely,
even though the QD completes its charge cycle with
near-unit probability.
The final value of $\langle P_{12}\rangle$ remains close
to $-1$, far from the target value of $+1$
[Fig.~\ref{fig:charge_transfer}(c)].
While the full-braid operation fails almost completely
in the conventional charge-transfer scheme, the desired
parity reversal is preserved in the fusion loop under
the same residual tunneling conditions.
As illustrated in Fig.~\ref{fig:charge_transfer}(d),
the fusion loop introduces an additional step between
the two charge transfers.
After loading the QD through $\gamma_2$, we switch off
both tunnel couplings and restore $E_d$ from $-E_0$
to $E_0$ while preserving the QD occupation.
The QD is then emptied through $\gamma_3$ by sweeping
$E_d$ from $E_0$ to $-E_0$ once again.
As shown in Fig.~\ref{fig:charge_transfer}(e),
$\langle P_{12}\rangle$ approaches $+1$ for both
$r=0$ and $r=0.05$, demonstrating the robustness
of the fusion loop against residual tunneling.

The origin of this robustness lies in the intrinsic
correlations between Majorana fusion channels.
This mechanism is most transparent at the point of
maximal parity-readout contrast,
$\delta=\arg(t_3/t_2)=\pi/2$, where $\gamma_2$ and
$\gamma_3$ couple to orthogonal Majorana components
of the QD.
The fusion channels of these four Majorana modes
are constrained by the conservation of joint fermion
parity,
\begin{equation}
Q=P_{A2}P_{B3}=-P_{AB}P_{23}.
\label{eq:fusion_constraint}
\end{equation}
For an initially empty QD, the eigenvalue $p=\pm1$
of $Q$ labels the two initial fusion channels of
$\gamma_2$ and $\gamma_3$.
Within each conserved parity sector, the relation
$P_{B3}=pP_{A2}$ holds throughout the evolution.
Consequently, the fusion channel of the actively
coupled pair determines how residual tunneling
through the other pair contributes to the relative
dynamical phase.

In the conventional charge-transfer scheme
[Fig.~\ref{fig:charge_transfer}(b)], both transfers
proceed along the lower energy branch and select
the vacuum fusion channel.
The parity constraint thus imposes the same fusion
parity on the weakly coupled pairs in the two
successive transfers, causing the relative dynamical
phases induced by residual tunneling to accumulate.

In the fusion loop [Fig.~\ref{fig:charge_transfer}(d)],
however, restoring the energy level of the isolated
QD introduces an additional zero-energy crossing
between the two transfers~\cite{Zhang26}.
As the QD level crosses zero, the empty and occupied
states exchange their order in energy.
Since the QD remains occupied, the subsequent
transfer proceeds along the upper energy branch,
thereby selecting the complementary fermionic
fusion channel.
Through the parity constraint in
Eq.~(\ref{eq:fusion_constraint}), this change of
fusion channel reverses the contribution of residual
tunneling to the relative dynamical phase.
For matched adiabatic sweeps, interchanging the
active and residual tunnel amplitudes leaves the
instantaneous spectrum unchanged in each parity
sector.
The two transfers thus accumulate equal and
opposite relative dynamical phases, which cancel
over the complete fusion loop, leaving the intrinsic
$\pi$ phase difference of the full braid intact.

Remarkably, this cancellation persists for arbitrary
fixed tunnel phases.
Although the relative tunneling phase modifies the
energy splitting between the fusion channels, the
joint fermion parity of the QD and the two MZMs
remains conserved.
Within each parity sector, interchanging the active
and residual tunnel couplings leaves the energy
spectrum unchanged.
The two matched adiabatic sweeps thus follow opposite
energy branches and accumulate equal and opposite
dynamical phases, irrespective of the phase difference.
Away from maximal parity-readout contrast, residual
tunneling may still introduce a small geometric
phase deviation, which remains independent of the
sweep duration in the adiabatic limit and vanishes
as $r\to0$.
Suppressing residual tunneling therefore improves
both the fidelity of fusion-based feedback and the
selectivity of parity readout.

\textit{Conclusion.}---
We have shown that deterministic Majorana braiding can
be realized through a sequence of projective parity
measurements followed by at most one outcome-dependent
full braid.
Although the measurement outcomes are intrinsically
random, the encoded quantum information is preserved
in every measurement branch, with the measurement
record uniquely identifying the required correction.
The same QD used for parity readout can implement
this correction through a nontrivial fusion loop.
By exploiting complementary fusion channels, the loop
further suppresses the dynamical phase induced by
residual tunneling without requiring additional
control of the superconducting phase.

Beyond individual exchanges, our approach provides
a general framework for implementing Clifford gates
through the interplay of measurement and fusion.
Within the single- and two-qubit encodings considered
here, the full Clifford group can be generated by
Majorana braiding.
Gates equivalent to full braids, such as the logical
Pauli gates, can be implemented directly through
fusion loops, dispensing with parity measurements
altogether.
For gates requiring elementary exchanges, the
measurement-induced byproducts can be tracked and
combined throughout the sequence, in analogy with
Pauli-frame tracking, and physically corrected only
at the end.
As illustrated in the Supplemental Material, this
strategy enables the deterministic implementation
of the $S$, Hadamard and controlled-$Z$ gates with
a reduced number of fusion operations.
The integration of parity readout and coherent fusion
control within a common QD--MZM architecture thus
provides a versatile route towards topological
quantum computation.

\textit{Acknowledgement.} This work is financially supported by National Natural Science Foundation of China Grants No. 11974271, 
 the Innovation Program for Quantum Science and Technology (Grant No. 2021ZD0302400), Natural Science Basic Research Program of Shaanxi Province (Grant No. 2026JC-JCQN-004), and Shaanxi Fundamental Science Research Project for Mathematics and Physics (Grant No.25JSY003) .

\end{document}